\documentclass[sigplan,10pt]{acmart}
\usepackage{amsmath,amsfonts}
\usepackage{algorithmic}
\usepackage{graphicx}
\usepackage{textcomp}
\usepackage{xcolor}
\usepackage{multirow}
 
\usepackage{pgfplotstable}
\usepackage{pgfplots}
\pgfplotsset{compat=1.18}
\usepackage{caption}
\usepgfplotslibrary{groupplots}
\usepackage{tikz}

\usepackage{pifont}
\usepackage{color, colortbl}
\definecolor{darkgreen}{rgb}{0,0.5,0}
\definecolor{dgreen}{rgb}{0.7,1,0.7}
\definecolor{lgreen}{rgb}{0.5,1,0.5}
\definecolor{llgreen}{rgb}{0.9,1,0.9}
\definecolor{green}{rgb}{0,1,0}
\definecolor{yellow}{rgb}{1,1,0}
\definecolor{lyellow}{rgb}{1,1,0.75}
\definecolor{red}{rgb}{1,0,0}
\definecolor{lred}{rgb}{1,0.85,0.85}
\definecolor{blue}{rgb}{0,0,1} 
\definecolor{lblue}{rgb}{0.3,0.3,1.0}
\definecolor{llblue}{rgb}{0.8,0.8,1.0}
\definecolor{gray}{gray}{0.50}
\definecolor{gray1}{gray}{0.40}
\definecolor{lgray}{gray}{0.75}
\definecolor{llgray}{gray}{0.95}
\definecolor{applegreen}{rgb}{0.55, 0.71, 0.0}
\definecolor{lightgreen}{rgb}{0.56, 0.93, 0.56}
\definecolor{palegreen}{rgb}{0.85, 1, 0.85}
 
\usepackage[linesnumbered,ruled,vlined]{algorithm2e}
 
\setcitestyle{sort&compress}
 
\usepackage{hyperref}
\usepackage{cleveref}
\usepackage{listings}
\definecolor{mygreen}{rgb}{0,0.6,0}
\definecolor{mygray}{rgb}{0.5,0.5,0.5}
\definecolor{mymauve}{rgb}{0.58,0,0.82}
 
\lstdefinestyle{customc}{
  belowcaptionskip=1\baselineskip,
  breaklines=true,
  xleftmargin=1em,                
  xrightmargin=1em,               
  language=c,
  numbers=left,
  firstnumber=1,
  emph={int,char,double,float,unsigned,__float128,half,bfloat16,quad,FlexFloat,flytes,Flytes,mpfr_t,vpfloat},
  emphstyle={\color{green!40!black}},
  numberfirstline=true,
  showstringspaces=false,
  frame=single,
  basicstyle=\ttfamily\lst@ifdisplaystyle\footnotesize\fi,
  keywordstyle=\bfseries\color{green!40!black},
  commentstyle=\itshape\color{purple!40!black},
  identifierstyle=\color{blue!40!black},
  stringstyle=\color{orange},
  morecomment=[l]{//},
}
 
\setcopyright{none}
\renewcommand\footnotetextcopyrightpermission[1]{}
 
\begin{document}
\pagestyle{plain}
 
\emergencystretch 3em
 
\title{Bridging Tiled Domain-Specific Languages to CPU Matrix Accelerator via MLIR Nano-Kernels}
 
\newcommand{\IntelATGAffiliation}{%
  \affiliation{%
    \institution{Intel Corporation}
    \city{}
    \state{}
    \country{}%
  }%
}
 
\author{Renato Golin}
\IntelATGAffiliation
 
\author{Julian Oppermann}
\IntelATGAffiliation
 
\author{Frank Schlimbach}
\IntelATGAffiliation
 
\author{Adam Siemieniuk}
\IntelATGAffiliation
 
\author{Arun Thangamani}
\IntelATGAffiliation
 
\author{Alexander Heinecke}
\IntelATGAffiliation
 
\label{sec:abstract}
\begin{abstract}
Tiled programming domain-specific languages (DSLs) such as Triton have become a common standard for expressing high-performance GPU kernels, enabling developers to encode architectural and algorithmic knowledge directly into the program structure to achieve peak throughput. In contrast, CPU execution of PyTorch graphs typically depends on library-function pattern matching with opaque fusion behavior and unpredictable performance characteristics.
In this work, we demonstrate that the tiling expertise captured at the DSL level can be re-targeted to CPU by lowering to upstream MLIR vector-level dialects, then leveraging existing linear algebra vectorization passes in MLIR to produce efficient CPU code. Our key contribution is a common MLIR framework in which Triton, cuTile and Helion kernels, together with a PyTorch-to-Linalg compiler (Lighthouse), converge on a shared register-tiled nano-kernel form, preserving tile-level intent while enabling MLIR's x86 vectorization passes to generate AMX instruction sequences.
On 24 KernelBench Level 2 kernels, the DSL paths reach geometric-mean speedups of up to $1.57\times$ over PyTorch Eager and $1.54\times$ over PyTorch Inductor on an AMX-enabled Intel Xeon, while the Lighthouse path, which starts from un-tiled PyTorch operations, stays below Eager ($0.56\times$). However, Helion and Lighthouse share the same lowering from the register tiling stage down, and yet differ by $2.8\times$. The gap likely lies in the stages Helion avoids: pure Torch-MLIR ingress, memory tiling, and buffer management.
\end{abstract}
 
 
 
\maketitle
\thispagestyle{plain}

\section{Introduction} 
\label{sec:introduction}
Modern Deep Learning (DL) and High-Performance Computing (HPC) workloads are fundamentally dominated by dense tensor contractions \cite{tpp}. To extract maximum CPU hardware performance, the industry has so far relied on vendor-optimized libraries (e.g., OpenBLAS~\cite{openblas}, Intel oneDNN~\cite{onednn}) or hand-crafted target-specific intrinsics or assembly kernels. However, these approaches can exhibit performance cliffs --- non-linear performance drops across small changes in program semantics.
 
On GPUs, the industry has long adopted direct kernel programming in CUDA \cite{cuda}, OpenCL \cite{opencl}, and SYCL~\cite{sycl} for the highest-performance kernels, with modest adoption on CPUs. Due to the increasing impracticality of applying these languages to common ML frameworks, Python DSLs were created and embedded into those frameworks, the most common of which is Triton \cite{triton}. While they still have to be programmed specifically to the target hardware, being embedded in the source program makes it easier to keep the logic in one place, and for the last few years, they have demonstrated extensibility and performance improvements over a range of scenarios~\cite{ansel2024pytorch2}.

\begin{figure}[t]
    \centering
    \includegraphics[width=\linewidth]{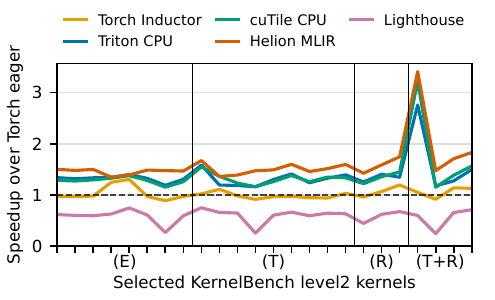}
    \caption{Skyline of the overall performance. Lines are drawn for readability only; kernels on the x-axis are independent. Baseline PyTorch Eager ($1\times$). All three DSLs perform consistently above PyTorch Inductor across all types of epilogues (element-wise, transcendental, reduction and both). Lighthouse (Torch-MLIR + upstream MLIR tiling and fusion) needs ingress, memory tiling and buffer management improvements. More details in  Table \ref{tab:geomean}, Figure \ref{fig:overall-results}, and Section \ref{sec:results}.}
    \label{fig:hero}
\end{figure}

However, due to non-existent or correctness-only CPU back-ends, these DSLs remain out of reach for CPU targets, which have so far relied extensively on specialized compilers, including Graph and MLIR-based~\cite{mlir} compilers for ML workloads~\cite{jianhui2024compiler, golin2024tppmlir, thangamani2025library}. Yet, compiling high-level, framework-agnostic representations down to hardware-specific execution paths remains notoriously challenging. Compilers often struggle with ``last-mile'' optimizations (like vectorization and register tiling) due to opaque intermediate representation and poor memory tiling, forcing them to either rely on external libraries and JIT runtime dependencies or face suboptimal hardware utilization. Since~\cite{thangamani2025library}, MLIR had support for these final steps, but lacked generic steps to produce forms they could operate on.
 
By writing new Triton kernels, cuTile~\cite{cutile} and Helion~\cite{helion} kernels, and using automated generators (frontier LLMs) to convert PyTorch and Triton kernels, we created a corpus of CPU-aware kernels to compile. We then reuse the existing upstream MLIR patterns for linear algebra and vector dialects, and demonstrate that it is possible and beneficial to use these abstractions for dense compute on CPU targets.
 
We also compare these three DSLs against the Lighthouse MLIR project~\cite{lighthouse}, an upstream Python-based MLIR compiler that provides direct access to MLIR's infrastructure, allowing existing dialects and passes to be used and new ones to be created. The comparison also lets us look for where a pure compiler pipeline loses performance (\Cref{sec:dis}).
 
A \emph{micro-kernel} is the memory-tiled form of a computation: loops over cache-resident blocks of data. A \emph{nano-kernel} is its register-tiled, vectorized form: a small loop nest whose body maps directly onto the target's matrix instructions, here Intel AMX. Both forms are described in \Cref{sec:mlir-framework}.
 
This paper makes the following contributions:
\begin{itemize}
    \item A common MLIR framework in which Lighthouse, Helion, Triton and cuTile converge on a shared nano-kernel form, which the upstream x86 vectorization passes of~\cite{thangamani2025library} lower to AMX instruction sequences.
    \item Additional vector tiling transforms in the upstream x86 dialect, which allow the tile-level IR of Triton and cuTile to enter that pipeline directly from the DSL.
    \item An evaluation of all four paths on 24 KernelBench Level 2 kernels on a 64-core AMX-enabled Xeon, against PyTorch Eager and PyTorch Inductor.
\end{itemize}

The evaluation shows that tiled DSLs are a short-cut to performance, not a replacement for the compiler: all three DSL paths outperform both PyTorch baselines on every kernel, yet they still rely on the compiler for the ``last-mile'' steps of register tiling and vectorization. The pure-compiler path (Lighthouse) is slower than PyTorch, but our fastest path (Helion) reuses most of the same infrastructure, which narrows the likely sources of the gap to ingress, memory tiling and buffer management. Kernel design still matters: kernel~37, the only kernel in
which the DSLs fuse the normalization into the GEMM, is also our largest outlier, at 2.6--3.4$\times$ over PyTorch across all three DSLs. Finally, Triton and cuTile kernels translated from one another by an LLM perform almost identically, consistent with both lowering to the same nano-kernel form.

\Cref{sec:motivation,sec:background} motivate the work and review the required background, \Cref{sec:mlir-framework} describes the framework, \Cref{sec:results} presents the results, which \Cref{sec:dis} discusses, and \Cref{sec:related,sec:fw,sec:con} cover related work, future work and conclusions.
 
\section{Motivation}
\label{sec:motivation}

The primary driver behind this work is the \textbf{memory wall} in modern multi-core processors. As compute engines become denser---specifically with the inclusion of matrix acceleration hardware like Intel Advanced Matrix Extensions (AMX)---the machine balance (the ratio of peak floating-point operations to memory bandwidth, in FLOPs per byte) increases dramatically, so kernels need a much higher operational intensity to stay compute-bound~\cite{roofline}. Under these conditions, performance is highly sensitive to cache locality, register reuse, and instruction alignment.
 
 
\subsection{Existing Limitations}
As compute extensions become more complex, introducing new load-store patterns, type packing, and new hardware programming abstractions, translating software loops and patterns into hardware-specific patterns becomes harder to generalize. While polyhedral analysis has been extensively used to expose inter-dependencies~\cite{feautrier1991dataflow,bondhugula2008pluto,grosser2012polly, polyhedral-study}, it may not capture complex hardware patterns and can impose additional lowering constraints by obscuring known tile-matchable patterns.
 
Achieving strong loop vectorization is historically difficult to automate using general-purpose compiler analyses. Even when targets have their own specialized vectorization passes, the problem of matching user code onto their particular input shapes is still very challenging.
 
Alternatively, previous approaches have used auto-tuning to find optimal parameters (e.g., cache block sizes, data layouts, and parallelization schemes)~\cite{whaley2001atlas,frigo1998fftw,tapus2002activeharmony,ansel2014opentuner}, but they require expensive, platform-specific sweep searches over imperfectly described architectural choices. A tuning model for one processor generation or matrix shape may suffer from a performance degradation when deployed on another. Even slight changes in the model or the target hardware can require auto-tuning to start from scratch. We do not claim to eliminate this cost: Helion, Triton, and cuTile kernels are specialized for the CPU evaluated here (\Cref{sec:results}). What the common framework changes is where tuning decisions are expressed and how they are lowered.
 
\subsection{Tiled DSLs}
These limitations share a common cause: by the time a compiler sees a conventional graph representation, the tile structure, fusion opportunities, and memory-locality decisions that matter most have often been lost. Tiled DSLs retain this information at the source level. We therefore investigate whether that information can be preserved through a common MLIR lowering path rather than rediscovered by target-specific heuristics; \Cref{sec:mlir-framework} describes the shared micro-kernel and nano-kernel forms that make this possible.
 
\section{Background}
\label{sec:background}
This work is based on the idea of Tensor Processing Primitives (TPPs)~\cite{tpp}, which act as low-level 2D tensor abstractions (such as \texttt{zero}, \texttt{add\_reduce}, and \texttt{brgemm}) that decouple the structural loop orchestrations of the compiler from the hardware-specific instructions. They provide a portable \textit{micro-kernel}~\cite{goto2008anatomy,vanzee2015blis} interface that can be specialized per target architecture.
 
We also make use of Space-Filling Curves (SFCs)~\cite{georganas2026sfc}, such as the Hilbert Curve, that map multidimensional coordinates (e.g., 2D matrix grids) into a 1D sequence while preserving spatial and temporal locality. Classic Hilbert curves require sides to be powers of two. In this work, we leverage Generalized Hilbert Curves \cite{cerveny2019gilbert} to handle arbitrary rectangular dimensions. By walking the 2D grid in a generalized 1D SFC sequence, the computation is expected to maintain high cache reuse of $A$ and $B$ sub-panels. In Triton and cuTile the SFC traversal is encoded in the kernels at the program level, while Lighthouse and Helion apply it as a compiler pass (\Cref{sec:mlir-framework}).
 
Finally, the hardware execution is mapped to the Intel matrix instruction extension to accelerate low-precision matrix operations. \textbf{Intel AMX}~\cite{intelamx} operates on 2D tile registers (up to 1 KB per tile) using tile multiplication instructions (e.g., \texttt{tdpbf16ps}) on packed BF16 and INT8 formats on the Emerald Rapids processor used here (newer generations add further formats such as FP16 and FP8). Data movement between memory and the tile registers uses the tile load and store instructions (e.g., \texttt{tileloadd}, \texttt{tilestored}), while element-wise operations, reductions and other operations are still performed with \textbf{AVX2/AVX512} instructions.

\section{MLIR Common Framework}
\label{sec:mlir-framework}
The general frameworks we use have three distinct stages: Ingress, a micro-kernel pipeline and a nano-kernel pipeline. Ingress converts the original program into a high-level IR, while the two pipelines progressively lower the IR to LLVM IR~\cite{lattner2004llvm}. The low-level \textit{nano-kernel} pipeline was contributed upstream by previous work \cite{thangamani2025library}, which is used by all frameworks to generate efficient CPU code. Different frameworks have different entry points and micro-kernel pipelines, but all of them converge into the same nano-kernel pipeline (\Cref{tab:projects}).
 
\begin{table*}[t]
    \centering
    \footnotesize
    \setlength{\tabcolsep}{13pt} 
    \renewcommand{\arraystretch}{1.1} 
    \resizebox{\textwidth}{!}{%
    \begin{tabular}{@{}lcccc@{}}
         & \textbf{Lighthouse} & \textbf{Helion} & \textbf{Triton} & \textbf{cuTile} \\
        \hline
        \textcolor{gray1}{Source Language} & \textcolor{gray1}{PyTorch} & \textcolor{gray1}{Helion} & \textcolor{gray1}{Triton} & \textcolor{gray1}{cuTile} \\
        \textcolor{gray1}{Conversion} & \textcolor{gray1}{Torch-MLIR} & \textcolor{gray1}{Torch-MLIR + Add-ons} & \textcolor{gray1}{Triton CPU} & \textcolor{gray1}{cuTile CPU} \\
        \hline
        \textbf{Ingress Form} & \textbf{Linalg} & \textbf{SCF/Linalg/Tensor} & \textbf{Triton IR} & \textbf{Tile IR} \\
        \hline
        \textcolor{gray1}{Memory Tiling} & \textcolor{gray1}{Linalg Tiling} & \textcolor{gray1}{-} & \textcolor{gray1}{-} & \textcolor{gray1}{-} \\
        \hline
        \textbf{Micro-kernel form} & \textbf{SCF/Linalg/Tensor} & \textbf{SCF/Linalg/Tensor} & \textbf{Triton IR} & \textbf{Tile IR} \\
        \hline
        \textcolor{gray1}{Conversion} & \textcolor{gray1}{-} & \textcolor{gray1}{-} & \textcolor{gray1}{Lower to vector} & \textcolor{gray1}{Lower to vector} \\
        \textcolor{gray1}{Register Tiling} & \textcolor{gray1}{Linalg Tiling} & \textcolor{gray1}{Linalg Tiling} & \textcolor{gray1}{x86 vector tiling} & \textcolor{gray1}{x86 vector tiling} \\
        \textcolor{gray1}{Vectorization} & \textcolor{gray1}{Linalg vectorization} & \textcolor{gray1}{Linalg vectorization} & \textcolor{gray1}{-} & \textcolor{gray1}{-} \\
        \hline
        \textbf{Nano-kernel form} & \textbf{Vector} & \textbf{Vector} & \textbf{Vector} & \textbf{Vector} \\
        \hline
        \textcolor{gray1}{AMX conversion} & \textcolor{gray1}{x86 vectorization} & \textcolor{gray1}{x86 vectorization} & \textcolor{gray1}{x86 vectorization} & \textcolor{gray1}{x86 vectorization} \\
        \hline
    \end{tabular}}
    \caption{Stages of all projects and their three main forms. Each stage aims to increase reuse of upstream MLIR passes. While the ingress and micro-kernel forms are not the same across all projects, they represent the same semantic level. All projects converge into the same nano-kernel form, to share the same low-level pipeline, with the MLIR upstream x86 vectorization passes.}
    \label{tab:projects}
\end{table*}
 
\subsection{Overview of the CPU Lowering Frameworks}
 
 
 
There are three key invariant forms that all four projects go through, though not necessarily with the same dialects (\Cref{tab:projects}):
\begin{enumerate}
    \item \textbf{Ingress}: The input dialect that is converted directly from the kernels, whether already tiled or not.
    \item \textbf{Micro-kernel}: Memory-tiled form. Loops over memory-focused tiles. Computation over a block of data, which is meant to be retained and distributed across the whole chip's cache hierarchy (L1, L2, L3).
    \item \textbf{Nano-kernel}: Register-tiled form. Micro-kernels are further broken down into smaller loops that represent the exact code sequence for the specialized x86 vectorization passes.
\end{enumerate}
 
In Lighthouse and Helion MLIR~\cite{helionmlir}, whose ingress is through the \texttt{linalg} dialect, we use existing upstream transforms~\cite{vasilache2022structured,lucke2024transform} on \texttt{linalg-on-tensors}. Both use it for register tiling, while Lighthouse also uses it for memory tiling.
 
For Triton CPU~\cite{tritoncpu} and cuTile CPU~\cite{cutilemlir}, the memory tiled forms (Triton IR and Tile IR) come from the DSLs and are directly converted to upstream MLIR \texttt{vector} dialect. Since the upstream register tiling transforms operate on \texttt{linalg}, we could not reuse them here. So, we created additional vector tiling transforms in the upstream x86 dialect for this purpose.
 
Afterwards, all four IR forms converge to a shared back-end. They are lowered into combinations of the MLIR \texttt{vector} and \texttt{control flow} dialects. Reusing upstream \texttt{x86} dialect's nano-kernel passes, they are mapped to \texttt{x86} dialect for special operations, and onto the \texttt{llvm} dialect for further lowering.
 
The following subsections describe how each front-end reaches the micro-kernel form and where its path diverges before entering the shared nano-kernel pipeline.
 
\subsection{Source Kernels}

We evaluate 24 KernelBench Level 2 kernels in inference mode (\Cref{tab:kernels} in \Cref{sec:results}). Each DSL path starts from a kernel written in that DSL, so tiling and fusion are decided in the source and not by the compiler. Triton and cuTile kernels also encode the space-filling-curve iteration order, while Helion leaves it to a compiler pass. Lighthouse is the exception: it compiles the original PyTorch module and has to derive all three in its own passes (\Cref{sec:lighthouse}).

The Helion kernels were generated from the PyTorch references with an LLM (GitHub Copilot, using Claude Opus 5.5 and GPT-6.2 Astra). Most Triton kernels were written by hand and specialized for the evaluated CPU, and the cuTile kernels were converted from them with the same LLM setup. The exception is kernel 37 (\texttt{Matmul\_Swish\_Sum\_GroupNorm}), whose Triton and cuTile versions were both LLM-converted from the Helion kernel. The output of each kernel is verified against PyTorch Eager following the \texttt{allclose} tolerance with relative difference $10^{-2}$.

\subsection{Lighthouse Pipeline}
\label{sec:lighthouse}

Lighthouse is an upstream MLIR-based compilation framework designed to ingest high-level models (e.g., from PyTorch Dynamo) and lower them to optimized CPU and GPU targets. It creates pipelines for specific motifs (e.g., matrix multiplication, element-wise operations), focused on a particular target (\Cref{fig:lighthouse_pipeline}). A compiler plugin converts the PyTorch operations to \texttt{linalg} on tensors solely through Torch-MLIR~\cite{torchmlir}; this ingress IR is neither tiled nor fused.

The micro-kernel stage therefore does in the compiler what the DSL kernels do in the source. Working on the value-based \texttt{linalg-on-tensors} form, it applies layout transformations, tensor packing (\texttt{linalg.pack} and \texttt{linalg.unpack}), loop tiling, operation fusion and a space-filling-curve iteration order, producing tiled loops in structured control flow (SCF) at the same level as Triton IR and Tile IR. This tests how well upstream MLIR can transform programs at a high-level representation to match the execution profile of a hardware target. The tiled IR is then register-tiled and vectorized into the \texttt{vector} form that the nano-kernel stage expects. Here, an MLIR pass also lowers the parallel loops to OpenMP.

The nano-kernel pipeline takes the vectorized IR above and runs upstream x86 nano-kernel lowering transformations, matching all special forms to efficient CPU code. Details of this pipeline can be found in \cite{thangamani2025library}. This is the part of the pipeline that all solutions in this paper reuse.

\subsection{Helion Pipeline}

In Helion, the kernel author makes the decisions that Lighthouse leaves to its compiler, such as cache-level tiling, operator fusion and data layout. The Helion MLIR back-end lowers the kernel's FX graphs to MLIR without revisiting these decisions. It combines Torch-MLIR with custom lowering extensions that turn the kernel's grid into parallel loops over output tiles and handle the DSL's other constructs, which Torch-MLIR cannot import. Lowering contractions and a few other PyTorch operations directly retains their kernel-level semantics, for example in-place accumulation at full precision. Torch-MLIR converts everything else, and the resulting ingress IR is already tiled and fused.

\begin{figure}[t]
  \centering
  \includegraphics[width=\linewidth]{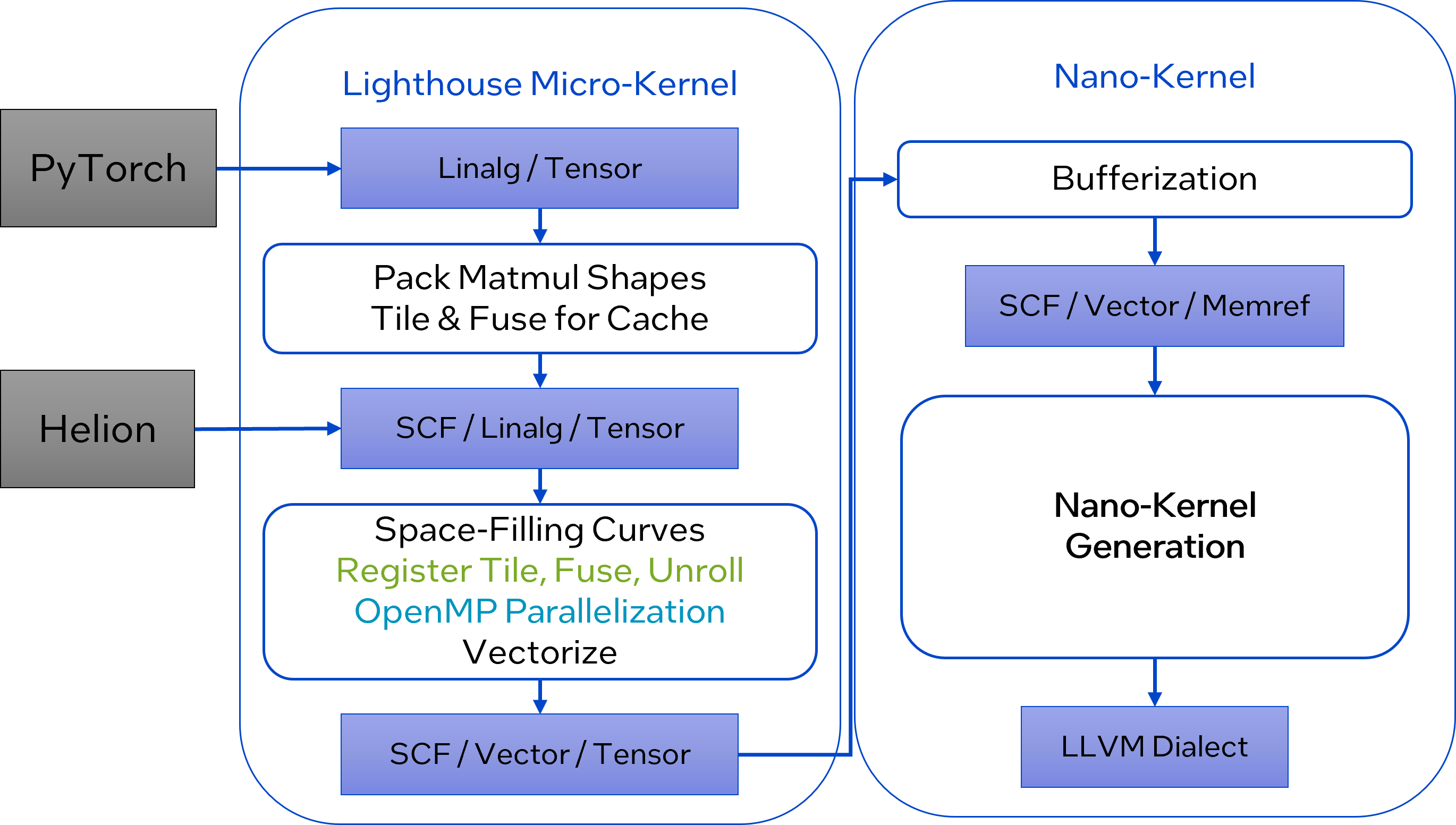}
  \caption{Lighthouse and Helion MLIR pipelines. PyTorch enters as \texttt{linalg} on tensors and is packed, tiled and fused for cache (micro-kernel stage). Helion already tiles for memory, so it enters after that step and shares the remaining stages. Register tiling and unrolling (green) run on tensors before vectorization. OpenMP parallelization (teal) is an MLIR pass on parallel loops, whereas Triton CPU and cuTile CPU rely on the OpenMP runtime (\Cref{fig:tile_dsl_pipeline}).}
  \Description{Diagram showing the compiler lowering flow with Lighthouse.}
  \label{fig:lighthouse_pipeline}
\end{figure}

The rest of the pipeline reuses Lighthouse's lowering (\Cref{fig:lighthouse_pipeline}). Packing and cache-level tiling are skipped, so the IR enters the micro-kernel stage at the SFC iteration order and follows the remaining steps down to the nano-kernel stage. The back-end adapts some of these steps to kernel-tiled IR, for example so that contractions can still be mapped onto the matrix units. Additional memory-management steps keep heap allocations out of the parallel loops. The two pipelines thus share most of their lowering. By design, they differ in whether the compiler or the kernel author makes the high-level decisions.



\begin{figure}[t]
  \centering
  \includegraphics[width=\linewidth]{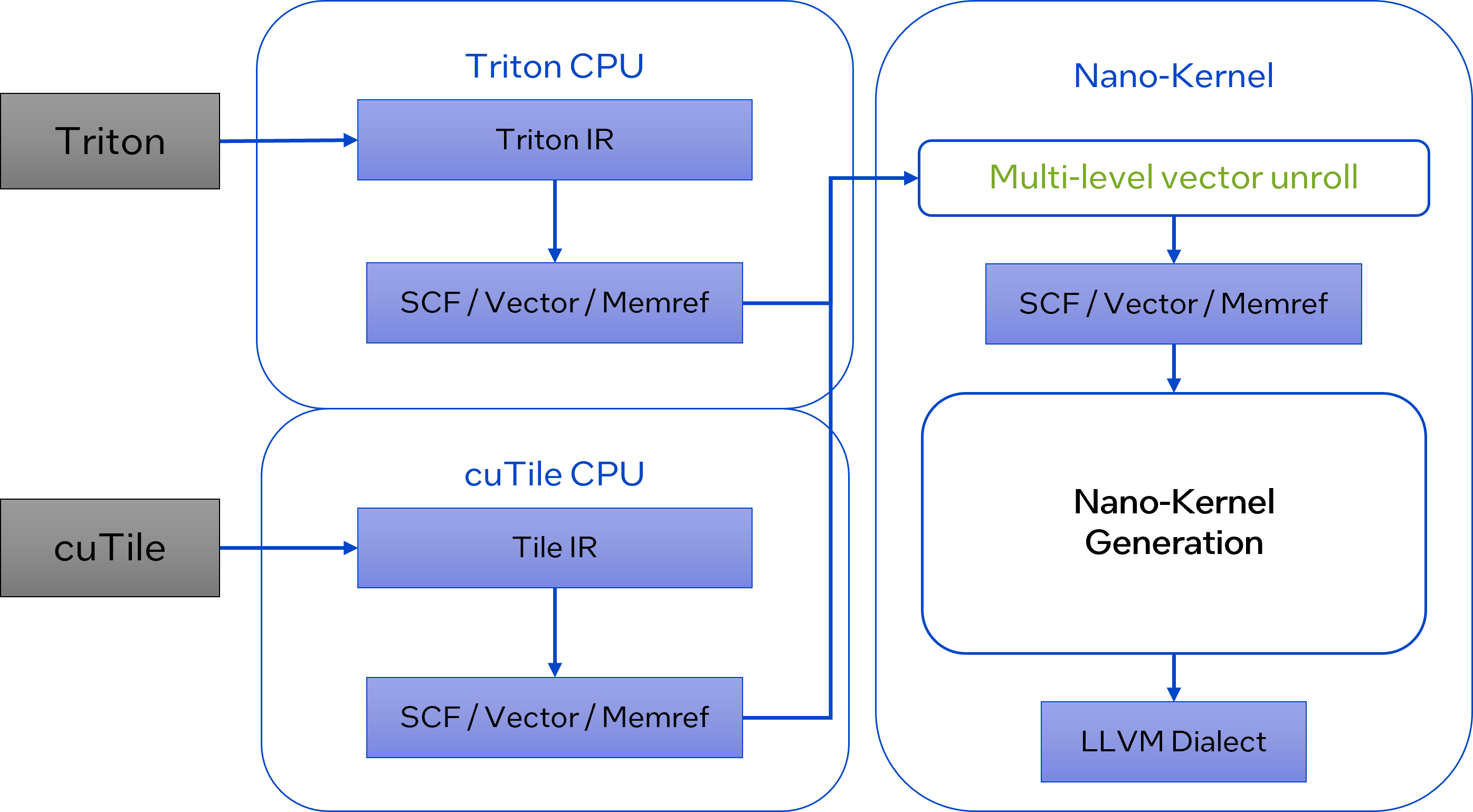}
  \caption{Triton CPU and cuTile CPU pipelines. The micro-kernel stage is already done at the DSL level. Unlike Lighthouse and Helion, register tiling (green, the multi-level vector unroll pass) operates directly on \texttt{vector} operations, since these DSLs give no access to \texttt{linalg}. OpenMP distribution happens later, in the runtime.}
  \Description{Diagram showing the compiler lowering flow with Triton CPU and cuTile CPU.}
  \label{fig:tile_dsl_pipeline}
\end{figure}
 
\subsection{Triton CPU Pipeline}

Triton kernels arrive already tiled and fused, and are invoked by executing a \emph{program} over a launch grid, with the mapping a 1D sequence of program IDs to cache-friendly 2D coordinates with a space-filling curve at the program level, not as a compiler pass.

The Triton CPU back-end leverages OpenMP as its low-level runtime.
Each program becomes the body of an OpenMP parallel-for loop which iterates over all points in the launch grid, using the default blocked scheduling mode.

The Triton compiler translates a single program at a time, hence its goal is to emit efficient \emph{single-threaded} code for statically-shaped tensor operations on dynamic offsets provided by the runtime.
Triton dialect operations are mapped to \texttt{arith}, \texttt{math}, \texttt{vector} and \texttt{memref} dialects.
Most operations in the Triton language have a 1:1 mapping to these upstream operations, however memory operations require special care.
Triton's tensor-of-pointers abstraction lacks structural information, some of which the CPU back-end tries to reconstruct by pattern matching.
In contrast, the load and store operations of the newer tensor-descriptor API map directly to \texttt{vector.transfer\_read/write} operations.
Efficient lowering of the mandatory out-of-bounds checks remains an open issue.
The last stage is the target-specific lowering, which, most importantly, handles the Triton \texttt{dot} operation.
In canonical matrix multiplication kernels, the \texttt{dot} operation is embedded in an accumulation loop along the common dimension.
In our x86-specific pass, we prepare this loop for the shared nano-kernel pipeline by widening the loop counter to the \texttt{index} type and hoisting loop invariant operations.
The \texttt{dot} operation is mapped to \texttt{vector.contract}, but in contrast to the Lighthouse and Helion paths, its shape still corresponds to the memory-tiled (micro-kernel) form, and therefore needs to be register-tiled. 

\paragraph{Multi-level vector unroll pattern}
MLIR's tiling infra-structure does not support \texttt{vector} operations, as arbitrary subvector extractions and insertions at loop-dependent indices would be costly.
However, in the context of tiled DSLs, we can leverage that the matrix multiplication represented by the contraction and its surrounding accumulation loop is commonly backed by memory.
This means that accesses to operand and accumulator tiles are represented as \texttt{vector.transfer\_read} and \texttt{vector.transfer\_write} operations, which we can easily rewrite to access smaller blocks.
We added a rewrite pattern to perform a ``multi-level vector unroll'' transformation (green in \Cref{fig:tile_dsl_pipeline}) in the \texttt{x86} dialect, tailored to this specific situation.
A target-specific hook, currently implemented for the AMX extension, attempts to compute suitable shapes for the register-tiled and nano-kernel forms, based on the shape and datatype of the memory-tiled contraction.
The contraction is decomposed into a loop nest around a register-tiled version of the accumulation loop, iterating over the $M$ and $N$ dimensions.
Tiling in the K dimension is supported through either a smaller step size or an additional nested accumulation loop.
The register-tiled body is then unrolled with the help of \texttt{vector}-dialect patterns, yielding the same nano-kernel form as the other lowering paths (\Cref{tab:projects}). 

\subsubsection{Working example}

Both Triton and cuTile DSLs are lowered to their own intermediate representations (Triton IR and Tile IR, respectively) and then lowered to the upstream \texttt{vector} dialect of MLIR. Below is a working example of Triton's lowering stages of a simple matrix multiplication kernel, across these representations.

Listings~\ref{lst:matmul-triton-src} and ~\ref{lst:matmul-ttir} show the standard Triton path, from the source to the Triton IR. Note how the \texttt{tl.dot} Python operation directly maps to the \texttt{tt.dot} MLIR operation in the Triton dialect, retaining the reduction loop. The loads of tensor descriptors in Triton map directly to Triton IR's \texttt{tt.descriptor\_load} operations.

\begin{lstlisting}[
  float=t,
  language=Python,
  caption={Triton matrix multiplication kernel (source), already tiled and with the $C$ tile preparation and write-back already out of the loop.},
  label={lst:matmul-triton-src},
]
def gemm_kernel(a_ptr, b_ptr, c_ptr, M, N, K,
                BLOCK_SIZE_M: tl.constexpr,
                BLOCK_SIZE_N: tl.constexpr,
                BLOCK_SIZE_K: tl.constexpr):
  # Omitted: set up tensor descriptors: 
  # a_desc, b_desc and c_desc

  m = tl.program_id(0) * BLOCK_SIZE_M
  n = tl.program_id(1) * BLOCK_SIZE_N

  c = tl.zeros((BLOCK_SIZE_M, BLOCK_SIZE_N),
               dtype=tl.float32)
  for k in range(0, K, BLOCK_SIZE_K):
    a = a_desc.load((m, k))
    b = b_desc.load((k, n))
    c = tl.dot(a, b, c, out_dtype=tl.float32)
  c_desc.store((m, n), c)
\end{lstlisting}

\begin{lstlisting}[
  float=b,
  caption={Triton IR (TTIR) produced from the kernel in Listing~\ref{lst:matmul-triton-src}. Note the static shapes and overall form (zero-initialized accumulation, stores sunk after the loop).},
  label={lst:matmul-ttir},
]
!lhsTy = tensor<16x32xbf16>
!rhsTy = tensor<32x32xbf16>
!accTy = tensor<16x32xf32>
// ...
%0 = arith.constant dense<0.0> : !accTy
%res = scf.for %k = %c0 to %K step %c32
  iter_args(%s = %0) -> (!accTy) : i32 {
  %a = tt.descriptor_load %a_desc[%m, %k] 
    : !tt.tensordesc<16x32xbf16> -> !lhsTy
  %b = tt.descriptor_load %b_desc[%k, %n]
    : !tt.tensordesc<32x32xbf16> -> !rhsTy
  %d = tt.dot %a, %b, %s
    : !lhsTy * !rhsTy -> !accTy
  scf.yield %d : !accTy
}
tt.descriptor_store %c_desc[%m, %n], %res
  : !tt.tensordesc<16x32xf32>, !accTy
// ...
\end{lstlisting}

Since the original tensor descriptors, and their lowered forms in Triton IR, have a static tile shape (e.g., \texttt{16x32} for the accumulator tile), the mapping into MLIR's \texttt{vector} and \texttt{memref} types is trivial. Listing~\ref{lst:matmul-regtiled} shows the MLIR form after preparations for the multi-level unroll transformation, which include widening the loop counter to the \texttt{index} type. The shape of the contraction remains unchanged.

\begin{lstlisting}[
  float=t,
  caption={MLIR upstream \texttt{vector} IR before multi-level unroll transformation.},
  label={lst:matmul-regtiled},
]
!inpMemTy = memref<?x?xbf16, strided<[?, 1]>>
!accMemTy = memref<?x?xf32, strided<[?, 1]>>
!lhsTy = vector<16x32xbf16>
!rhsTy = vector<32x32xbf16>
!accTy = vector<16x32xf32>
// ...
%0 = arith.constant dense<0.0> : !accTy
%res = scf.for %k = %c0 to %K step %c32
  iter_args(%s = %0) -> (!accTy) {
  %a = vector.transfer_read %refA[%m, %k],
    /*all in_bounds*/ : !inpMemTy, !lhsTy
  %b = vector.transfer_read %refB[%k, %n],
    /*all in_bounds*/ : !inpMemTy, !rhsTy
  %d = vector.contract /*canon. matmul*/
    %a, %b, %s : !lhsTy, !rhsTy into !accTy
  scf.yield %d : !accTy
}
vector.transfer_write %res, %refC[%m, %n]
  /*all in_bounds*/ : !accTy, !accMemTy
// ...
\end{lstlisting}

Finally, the multi-level unroll pass transforms that form to the target-specific shapes. Here, a single AMX \texttt{tdpbf16ps} instruction corresponds to a contraction onto a \texttt{16x16} accumulator tile. The resulting nano-kernel level IR shown in Listing~\ref{lst:matmul-nanokernel} becomes a loop over loads and contractions with independent accumulation chains. Accumulator writes remain after the loop, as per the original program. Note that this example did not require insertion of a loop nest to facilitate tiling at the vector level, as the 1x2 layout of AMX tile multiplications can be fully unrolled without exceeding the eight available tile registers. The final AMX vectorization pass~\cite{thangamani2025library} can now convert the kernel to appropriate hardware intrinsics and lower to LLVM.

\begin{lstlisting}[
  float=t,
  caption={Nano-kernel MLIR after lowering. Here, the \texttt{vector.contract} operation gets converted to AMX's \texttt{x86.amx.tile\_mulf}, then \texttt{tdpbf16ps} at the LLVM level},
  label={lst:matmul-nanokernel},
]
!inpMemTy = memref<?x?xbf16, strided<[?, 1]>>
!accMemTy = memref<?x?xf32, strided<[?, 1]>>
!lhsSvTy = memref<16x32xbf16,
                  strided<[?, 1], offset: ?>>
!rhsSvTy = memref<32x32xbf16,
                  strided<[?, 1], offset: ?>>
!accSvTy = memref<16x32xf32,
                  strided<[?, 1], offset: ?>>
!lhsTy = vector<16x32xbf16>
!rhsTy = vector<32x16xbf16>
!accTy = vector<16x16xf32>
// ...
%0 = arith.constant dense<0.0> : !accTy
%svC = memref.subview %refC[%m, %n]
  [16, 32] [1, 1] : !accMemTy to !accSvTy
%res:2 = scf.for %k = %c0 to %K step %c32
  iter_args(%s0 = %0, %s1 = %0)
   -> (!accTy, !accTy) {
  %svA = memref.subview %refA[%m, %k]
    [16, 32] [1, 1] : !inpMemTy to !lhsSvTy
  %svB = memref.subview %refB[%k, %n]
    [32, 32] [1, 1] : !inpMemTy to !rhsSvTy
  %a = vector.transfer_read %svA[%c0, %c0],
    /*all in_bounds*/ : !lhsSvTy, !lhsTy
  %b0 = vector.transfer_read %svB[%c0, %c0],
    /*all in_bounds*/ : !rhsSvTy, !rhsTy
  %b1 = vector.transfer_read %svB[%c0, %c16],
    /*all in_bounds*/ : !rhsSvTy, !rhsTy
  %d0 = vector.contract /*canon. matmul*/
    %a, %b0, %s0 : !lhsTy, !rhsTy into !accTy
  %d1 = vector.contract /*canon. matmul*/
    %a, %b1, %s1 : !lhsTy, !rhsTy into !accTy
  scf.yield %d0, %d1 : !accTy, !accTy
}
vector.transfer_write %res#0, %svC[%c0, %c0]
  /*all in_bounds*/ : !accTy, !accSvTy
vector.transfer_write %res#1, %svC[%c0, %c16]
  /*all in_bounds*/ : !accTy, !accSvTy
// ...
\end{lstlisting}

\subsection{cuTile CPU Pipeline}
 
Tile IR is NVIDIA's low-level virtual instruction set for tile-based
programs~\cite{tileir}.
Like Triton, it represents kernels as grids of logical \emph{tile blocks}
operating on statically shaped tiles. Memory accesses use either tensors
of pointers or structured tensor views~\cite{tileir}.

Our CPU path intercepts the Tile IR that cuTile generates and lowers
it to upstream MLIR dialects. Each kernel becomes
a function for a single tile block, with block coordinates and grid
dimensions supplied as arguments by the launcher. Separate signature
conversions adapt the function to the launcher's calling convention.
As in Triton CPU, the CPU back-end leverages OpenMP as low-level runtime.
 
Tile IR computations are mapped to \texttt{arith}, \texttt{math},
\texttt{vector}, \texttt{memref}, and \texttt{scf} operations, with matrix
multiplications represented as vector contractions. As in Triton CPU,
memory operations require particular care. Structured views map to vector
transfers, while regular pointer arithmetic is analyzed to recover views
where possible. Remaining pointer-tile accesses use gathers and scatters,
preserving masks and load padding.
 
The lowering finishes by simplifying loops and vector accesses and preparing gathers and scatters for LLVM lowering. From this point the path is identical to Triton CPU's: the same multi-level vector unroll pass register-tiles the contractions before the shared nano-kernel pipeline (\Cref{fig:tile_dsl_pipeline}). As in Triton, the space-filling-curve order over the launch grid is written in the kernel.

\subsection{Kernel Auto-tuning and Other Source-Level Optimizations}

In the context of tiled DSLs, high-level optimizations are often performed at the source-code level. Our benchmark kernels for the various DSLs can therefore be understood as a tailored and optimized implementation of the selected subset of KernelBench for the concrete backend. Best-known implementations of matrix multiplication and reduction primitives are provided as utilities that provide hooks for model-specific epilogue operations.

\paragraph{eval-mode and freezing}
We simulate an inference setting by activating the \emph{eval-mode} on the benchmark model and enabling \emph{freezing} in PyTorch. Our DSL kernels exploit that certain PyTorch operators become algorithmically simpler in eval-mode: For example, the \texttt{BatchNorm1d} layer is reduced to a per-channel affine expression, and the \texttt{Dropout} layer becomes a no-op. Freezing makes the weight matrix of a \emph{Linear} layer constant, and thus legal to pre-pack during the warm-up phase.

\paragraph{Buffer management}
PyTorch Inductor plans memory within a compiled graph so that the buffers of intermediate results are removed or reused~\cite{ansel2024pytorch2}. Our DSL helpers also reuse buffers across calls by allocating large tensors, result included, from a persistent buffer pool. The pool acts as a caching allocator that keeps a buffer when its last reference is dropped and hands it to the next request of the same size. Repeated calls thus work in memory that is already allocated instead of requesting fresh pages from the operating system every time.


\paragraph{Persistent kernel approach (Triton/cuTile)}
While the space-filling curve and OpenMP's default thread scheduling ensure that each core processes a cache-friendly sequence of adjacent tiles, there is a constant overhead per grid point for establishing coordinates, memory sub-views and configuring the AMX unit.
Hence, it is preferable to make the launch grid coarser and move the iteration over subsequences of the SFC into the kernel code, following the \emph{persistent kernel} approach~\cite{gupta2012persistent,triton-persistent-matmul}.
Our implementation can either be fully persistent (i.e., one program per core) and operate on a static partition of the output tensor, or follow a hybrid approach with smaller partitions, which can be beneficial in conjunction with blocking along the K-dimension.

\paragraph{Auto-tuning}
A common feature among the Python-based DSLs is an annotation to auto-tune a kernel by trying out different parameter combinations.
For Triton and cuTile, we auto-tune the blocking factor for the K dimension and the number of programs per core in the SFC-based matrix multiplication kernel, thereby tweaking the size of the implicit working set.
Note that we cannot make the block sizes subject to auto-tuning, as it would conflict with weight pre-packing, and computation of the SFC, which depends on how many blocks the curve needs to cover.
Hence, we express the matrix multiplication kernel in terms of the target-specific register-tiled shape.
In Helion, the pre-packed weights likewise fix the width of the matrix multiplication tiles.
Since the problem sizes and the target hardware are known, the remaining parameters follow heuristics on the problem shape, the thread count and the cache sizes instead of being auto-tuned.

\section{Results}
\label{sec:results}
\subsection{Benchmark Setup}

All our benchmarks used a Xeon Platinum 8592+ (Emerald Rapids - EMR) with Advanced Matrix Extensions (AMX) using the \texttt{bf16} data type. We use all 64 cores of a single socket and measure the overall performance across all cores. For stability, we have disabled the \textit{turbo} option (fixed at 1.9 GHz, the processor's base frequency). We build all projects with the same compiler (clang 21.1.8) on a Rocky Linux 10.2. 

Each project uses its own version of LLVM, all of them recent and regularly updated. This is a requirement of their upstream projects and cannot change. Every project depends directly on upstream LLVM at build time, and the passes we rely on are present in all of them. We do not expect differences in LLVM's x86 target lowering between these versions to affect the results, since that back-end is mature and changes slowly.

We use kernels from KernelBench~\cite{ouyang2025kernelbench} Level 2 (\Cref{tab:kernels}). For reproducibility, we run them with the AI-Bench project~\cite{aibench}, which supports all projects above and measures them all in the same way. All runs, including the PyTorch Eager and Inductor baselines, execute on the same machine with \texttt{bf16} data and AMX enabled; for the baselines, PyTorch Eager uses oneDNN calls, dispatching to its AMX kernels. Threading is handled by OpenMP in every case, with the same settings for all runs using \texttt{OMP\_NUM\_THREADS=64} and \texttt{KMP\_AFFINITY=granularity=fine,compact,1,0} environment variables over the same library version.

Each kernel is compiled with the different projects (including the PyTorch baselines) and run 1,000 iterations (after 100 warm-up iterations). The performance is measured in TFLOPS (or TFLOP/s) by calculating the number of operations in the matrix multiplication (ignoring the element-wise afterwards) per kernel and dividing by the time taken. Each kernel runs after a cache invalidation pass (at the AI-Bench level) to guarantee the caches are cold at the time of execution.

Each configuration was run 10 times; each run reports the mean of 1,000 iterations, and we average the 10 runs. We checked for outliers (very few), and both mean and median differ by less than 3\% for each kernel over all 10 runs.

For cross-project comparisons, we normalize all values relative to our baseline, PyTorch Eager (\Cref{fig:overall-results}). \Cref{tab:geomean} shows the geometric mean of each project against both PyTorch Eager and Inductor over the same benchmarking regime. Inductor runs with \texttt{freezing} and \texttt{max-autotune} options and all runs have followed the PyTorch documentation for running kernels on Intel CPUs~\cite{pytorchIntel} using \texttt{TCMalloc} as a replacement memory allocator.

Our objective was to show various DSLs and one compiler path, sharing the same infrastructure to achieve competitive results on CPUs, so we restricted our benchmarks to a single CPU micro-architecture. Both Lighthouse and Triton CPU projects have public recurring tests on Arm machines, but there are no equivalent nano-kernel passes for the Arm architecture upstream, so the framework's retargetability remains unverified.

To reproduce our benchmarks, use the script \texttt{infra/scripts/dsl-paper-eval.sh} in the AI-Bench repository~\cite{aibench} (branch \texttt{dsl-paper-eval}) on an Emerald Rapids machine. The EMR architecture is available on various cloud providers. The benchmark should work on any machine supporting AMX (e.g., Sapphire Rapids and Granite Rapids), however, not necessarily with the same performance trade-offs.

\subsection{Benchmark Selection}

We run the same benchmarks across all four projects, in addition to PyTorch Eager, which lowers only key operations to oneDNN kernels, and PyTorch Inductor~\cite{ansel2024pytorch2}, which can find more fusion opportunities. Both PyTorch runs use the existing CPU back-end, not the ones in this paper.

To test a variety of common GEMM-based patterns in AI models, and demonstrate the fusion ability of each project, we selected 24 kernels from KernelBench Level 2 (\Cref{tab:kernels}). Each has one matrix multiplication followed by element-wise operations. Eight have nothing else, nine also have transcendental functions (e.g., Swish, Mish, GELU, Tanh), three have additional reductions (e.g., Sum, Group Norm), and four have both. Note, we are testing inference workloads, not training, so some normalizations, like BatchNorm, do not perform reductions.

While the DSLs support many more level 2 kernels, Torch-MLIR does not. Therefore, we limited ourselves to the matrix-multiplication-based kernels that the Lighthouse project could run successfully, to allow for a like-for-like comparison and analysis.

The input parameters ($M$, $N$, $K$, $batch$) were selected from known-good sizes (mostly between 1k and 8k, with some outliers -- 128 ~ 32k -- to test different shapes) for whole-socket CPU lists for the AI-Bench tool (\texttt{problems/specs/KernelBench/level2} YAML files) before this evaluation.

\begin{table}[t]
    \centering
    \footnotesize
    \renewcommand{\arraystretch}{1.1}
    \begin{tabular}{@{}p{\columnwidth}@{}}
        \textbf{Element-wise only (8)} \\
        \hline
        \raggedright\scriptsize\ttfamily
        9\_Matmul\_Subtract\_Multiply\_ReLU, 12\_Gemm\_Multiply\_LeakyReLU, 
        33\_Gemm\_Scale\_BatchNorm, 39\_Gemm\_Scale\_BatchNorm, 40\_Matmul\_Scaling\_ResidualAdd, 63\_Gemm\_ReLU\_Divide, 68\_Matmul\_Min\_Subtract, 76\_Gemm\_Add\_ReLU
        \tabularnewline[4pt]

        \textbf{Transcendental (9)} \\
        \hline
        \raggedright\scriptsize\ttfamily
        29\_Matmul\_Mish\_Mish, 41\_Gemm\_BatchNorm\_GELU\_ReLU, 53\_Gemm\_Scaling\_Hardtanh\_GELU, 59\_Matmul\_Swish\_Scaling, 70\_Gemm\_Sigmoid\_Scaling\_ResidualAdd, 81\_Gemm\_Swish\_Divide\_Clamp\_Tanh\_Clamp, 86\_Matmul\_Divide\_GELU, 95\_Matmul\_Add\_Swish\_Tanh\_GELU\_Hardtanh, 97\_Matmul\_BatchNorm\_BiasAdd\_Divide\_Swish
        \tabularnewline[4pt]

        \textbf{Reduction (3)} \\
        \hline
        \raggedright\scriptsize\ttfamily
        14\_Gemm\_Divide\_Sum\_Scaling, 30\_Gemm\_GroupNorm\_Hardtanh, 62\_Matmul\_GroupNorm\_LeakyReLU\_Sum
        \tabularnewline[4pt]

        \textbf{Transcendental and reduction (4)} \\
        \hline
        \raggedright\scriptsize\ttfamily
        37\_Matmul\_Swish\_Sum\_GroupNorm, 56\_Matmul\_Sigmoid\_Sum, 88\_Gemm\_GroupNorm\_Swish\_Multiply\_Swish, 94\_Gemm\_BiasAdd\_Hardtanh\_Mish\_GroupNorm
        \tabularnewline
    \end{tabular}
    \caption{The 24 selected KernelBench Level 2 kernels executed in inference mode, grouped by the operations that accompany the matrix multiplication. All kernels contain element-wise operations; the classes differ in whether they also contain transcendental functions, reductions, or both.}
    \label{tab:kernels}
\end{table}

\subsection{Performance Comparison}

\begin{table}[b]
    \centering
    \footnotesize
    \setlength{\tabcolsep}{13pt} 
    \renewcommand{\arraystretch}{1.1} 
    \begin{tabular}{@{}lcc@{}}
        \textbf{Project} & \textbf{vs. PyTorch Eager} & \textbf{vs. PyTorch Inductor} \\
        \hline
        \textbf{Triton CPU} & 1.35$\times$ & 1.33$\times$ \\
        \textbf{cuTile CPU} & 1.36$\times$ & 1.33$\times$ \\
        \textbf{Helion MLIR} & \textbf{1.57$\times$} & \textbf{1.54$\times$} \\
        \textbf{Lighthouse} & 0.56$\times$ & 0.55$\times$ \\
    \end{tabular}
    \caption{Geometric-mean speedup of each project over PyTorch Eager and over PyTorch Inductor (higher is better).}
    \label{tab:geomean}
\end{table}

\begin{figure*}[t]
    \centering
    \includegraphics[width=\linewidth]{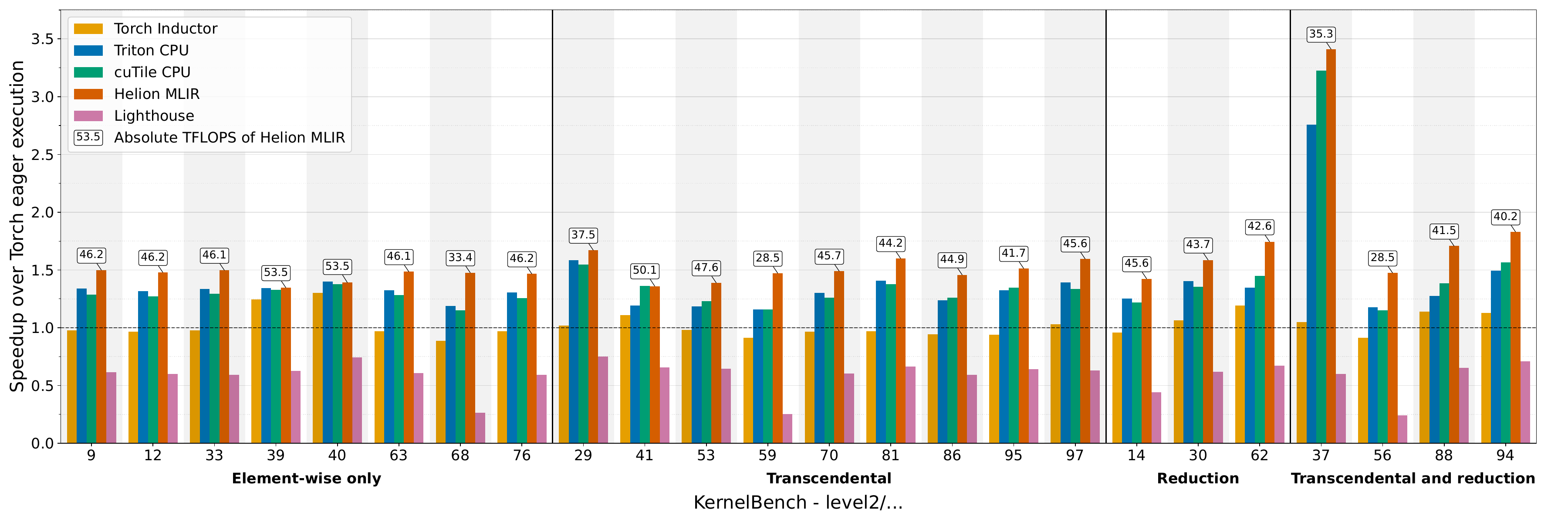}
    \caption{Per-kernel speedup of each project over PyTorch Eager (baseline $=1\times$, higher is better) on the 24 KernelBench Level 2 kernels. Numbers above bars are TFLOP/s of our fastest run, Helion.}
    \label{fig:overall-results}
\end{figure*}

\Cref{fig:overall-results} shows the result of all projects together. The baseline ($1\times$) is PyTorch Eager, which runs operation by operation and dispatches only key operations to oneDNN kernels. However, many of these Level 2 kernels have more operations than just the key ones, and the epilogue code is executed separately. PyTorch Inductor has more advanced fusion capabilities, and is able to find opportunities even when oneDNN does not have one. However, upstream Inductor does not use MLIR's nano-kernel transformations, which our DSL approaches share.

Triton, Helion and cuTile have specialized implementations at the language level, so no special matching is necessary, with tiling, fusion, and caching opportunities implemented directly, especially after auto-tuning in Triton and cuTile cases. When lowered to the compiler-generated nano-kernels in upstream MLIR, they consistently outperform both PyTorch Eager and Inductor in the kernels we tested (Section~\ref{sec:dsl-discussion}).

The outlier is pure Lighthouse, which is slower than PyTorch Eager in our runs. Given that it uses the same infrastructure as all other solutions in this paper from register tiling downwards, the gap likely originates before that point (Section~\ref{sec:lighthouse-discussion}).

Overall, these results suggest that the shared passes are extensible, and that downstream dialects can be converted into the upstream \texttt{vector} dialect to reuse the upstream passes with high-performing results.

\section{Discussion}
\label{sec:dis}
Previous work \cite{golin2024tppmlir, thangamani2025library} has demonstrated that compilers can run high-level optimizations (packing, tiling, fusion, propagation, distribution) as well as low-level optimizations (register blocking and unrolling, register and instruction selection, software pipelining, caching strategies) and approach the performance of vendor-optimized libraries. However, both works demonstrated results based on an IR that was generated by a custom tool, or heavily modified from PyTorch models.
 
Meanwhile, the upstream development of the Lighthouse project has enabled rapid compiler prototyping in Python, and exposed PyTorch models into MLIR, but still had a significant gap against the PyTorch baselines and our previous efforts. In this work, we set out to understand where those bottlenecks were, and how we can leverage DSLs to close that gap. In essence, we apply to CPUs a process previously used for GPUs. The most important outcome we wanted to achieve is to demonstrate that an MLIR compiler can match or beat library-based execution via DSLs, but we also wanted to pinpoint where in the Lighthouse pipeline the biggest bottleneck lies, so we can fix the issues in the upstream projects (MLIR, Torch-MLIR, etc.).

\subsection{DSL Performance}
\label{sec:dsl-discussion}

The two low-level DSLs (Triton and cuTile) perform similarly, as they sit at the same abstraction level, using similar kernels (LLM-generated from one another), lowering strategies, and the same low-level compiler pipeline. Since their kernels were converted between representations using an LLM, the performance parity was consistent with the fact that their representations lower to the same efficient nano-kernel forms, for the compiler to generate efficient code.

In contrast, Helion reuses most of Lighthouse's pipeline, including register tiling at \texttt{linalg} level. This suggests that the largest performance gaps from a pure compiler solution lie in the Torch-MLIR lowering, memory tiling passes, and buffer management (\Cref{tab:projects}).

With DSLs, developers are responsible for choosing tiling parameters when writing the kernels, which are then converted to MLIR via their own means in a micro-kernel shape (either Linalg or Vector), and the nano-kernel stage can directly assume the correct forms and shapes, and generate efficient code. Whether the register tiling is done at the \texttt{linalg} or the \texttt{vector} level does not appear to change the performance characteristics of the resulting code in our runs, although the front-ends differ in other ways that we did not control for. The nano-kernel lowering is identical (upstream) for all projects.
 
Another benefit in the DSL case is that the developers will see performance regressions during their normal development process and will be able to correct them while developing the kernels. This does require a more specialized knowledge of the architecture, but the \textit{performance DSL development stage} usually happens before the general compiler usage, done by developers more familiar with the model and the hardware constraints.
 
DSL experimentation can quickly lead to high-performance kernels, bringing early results to new models and new target architectures. The discovered paths can also be used to guide compilers to perform the same transformations automatically to similar motifs.

\subsection{Performance Gap Between DSLs}
\label{sec:dsl-gaps}
Helion runs on average about 1.15$\times$ faster than both Triton and cuTile. The nano-kernels are the same, and the implementations differ mainly in how they tile the work for threads and caches.
On most kernels, the Helion implementation sizes the work of each thread so that the reused weights and input fit in the core's L2 cache. In the Triton and cuTile implementations, the reused data does not fit, so parts of it have to be loaded from the L3 cache again.

Differences in memory tiling also widen the gap on kernels~56 and~59, where Triton and cuTile stall longer on repeated input loads from L3. On kernels~62 and~88, Helion gains further in the GroupNorm by processing many groups per tile instead of one. By contrast, all three DSL implementations tile kernels~39 and~40 in the same way and perform on par.

\subsection{Outlier: Kernel 37}
\label{sec:results-k37}

Kernel~37 computes $\mathrm{GroupNorm}(\mathrm{Swish}(xW + b_1) + b_2)$, with 16 groups of 256 channels. It is the largest outlier in our results: the three DSL implementations run 2.6--3.4$\times$ faster than both PyTorch Eager and Inductor. The DSL kernels themselves are not near peak performance (up to 35~TFLOP/s). The large speedup comes from the slow baselines, which run the GEMM separately from the rest of the kernel.

This is the only kernel in our set in which the DSLs fuse a GroupNorm into the GEMM. Each tile covers a block of rows and exactly one group of 256 channels, and accumulates over the full $K$ dimension. As a result, both biases, the Swish, the group statistics, and the normalization itself are all applied in the epilogue on the \texttt{fp32} accumulator, and the output is written to memory only once.

This fused design comes from extra work at the DSL level, not from the compiler. We spent longer on Kernel~37 than on the other kernels, using LLM assistance to find fusion opportunities in Helion. The resulting design was then adopted by the cuTile and Triton implementations, propagating the performance improvements over the poor baseline. Because memory tiling and fusion are already fixed when the kernel reaches MLIR, the rest of our pipeline only has to lower it faithfully: as with every other kernel, the register-level passes match each pattern to its nano-kernel.

\subsection{Lighthouse Shortcomings}
\label{sec:lighthouse-discussion}

Lighthouse and Helion share almost their entire pipelines, but their performance varies significantly. We hypothesize three contributing factors, which we have not yet isolated: poor IR forms from Torch-MLIR lowering, weaker high-level tiling without target information, and less efficient buffer management and runtime integration.

First, Torch-MLIR lowering. We identified a number of lowering issues with Torch-MLIR. Helion also uses Torch-MLIR, but only where it lowers to reasonable IR, and relies on its own back-end otherwise, whereas Lighthouse still uses the poor forms. Moving Helion's additions to Lighthouse or Torch-MLIR would confirm this belief, but it is beyond the scope of this paper, and will be left for future work.

Second, the high-level cache-aware tiling passes in Lighthouse have no target information and are still not as robust as they should be to tackle complex graphs such as KernelBench. From our experience developing Lighthouse, finding the right parameters without a cost model has not converged to reasonable results for arbitrary kernels.

Third, the DSLs employ buffer reuse optimizations to minimize intermediate heap allocations. For example, Triton features a specialized runtime integration with PyTorch. Even though Lighthouse uses a similar PyTorch JIT compiler bypass, it does not (yet) have the same level of integration and ends up allocating more temporary values, repeating computation and copying results over to different buffers. With the extra buffers in the code, MLIR bufferization introduces unnecessary allocations and copies that the other solutions (including TPP-MLIR~\cite{golin2024tppmlir}) did not have.
 
\section{Related Work}
\label{sec:related}
There have been a number of previous attempts at building frameworks for accelerating machine-learning motifs on CPUs. We build on these results to extend dense linear algebra support for CPU targets.
 
\subsection{Vendor-Optimized Libraries}
Widely used standards for deep learning execution on modern CPUs are vendor-optimized libraries like \textbf{Intel oneDNN}~\cite{onednn} and \textbf{Arm Compute Library (ACL)}~\cite{acl}. While these libraries deliver high peak performance, they can exhibit performance cliffs when encountering non-standard matrix aspect ratios, which may stem from their reliance on hand-crafted schedule heuristics.
 
\subsection{Tensor Compilers}
Alternative frameworks like \textbf{TVM}~\cite{tvm2018}, \textbf{IREE}~\cite{iree}, \textbf{Halide}~\cite{halide2013}, and \textbf{TPP-MLIR}~\cite{golin2024tppmlir} treat tensors as first-class citizens and automate loop nesting. However, general-purpose compilers frequently struggle to automate target-specific vectorization and register-tiling on highly complex architectures like Intel AMX without relying on extensive auto-tuning and cost models. Polyhedral frameworks such as \textbf{Polly}~\cite{grosser2012polly} automate loop transformations but do not by themselves select target-specific tile and register shapes. Our approach instead takes the tiling decisions encoded in the DSL kernels (or, for Lighthouse, in its tiling passes) and lowers them through a shared register-tiling and nano-kernel pipeline.
 
\subsection{Space-Filling Curves in GEMM Optimization}
The application of Space-Filling Curves (SFCs) to matrix multiplication has primarily been explored in two settings: distributed-memory communication-avoiding (CA) algorithms and shared-memory tensor layout optimizations.
 
In distributed systems, 2.5D/3D CA algorithms minimize communication volume along the critical path~\cite{solomonik2011communication}, though adapting these schemes to shared-memory architectures introduces non-trivial runtime overhead. In shared memory, prior approaches~\cite{heinecke2008parallel} applied SFC traversals directly to physical memory layouts; however, this strategy struggled to generalize, incurring complex micro-kernel indexing overhead with modest performance gains over hand-tuned libraries.
 
Recently, Georganas et al.~\cite{georganas2026sfc} introduced SFC-CA GEMM, demonstrating that combining Generalized Hilbert Curves with shared-memory replication and compiler-composed BRGEMM register tiling yields a compact, shape-oblivious execution path that outperforms vendor libraries on CPUs. In this work, we build upon these locality-preserving principles by applying SFC traversal in the Triton and cuTile kernels at the program level, and as a compiler pass in Lighthouse and Helion, ahead of the shared nano-kernel stage that drives target-specific AMX code generation; its effect is not isolated in our evaluation (\Cref{sec:results}).
 
\section{Future Work}
\label{sec:fw}
\label{sec:future_work}
This work suggests several directions for future improvement, which can be split into three categories.
 
First, with ML models and motifs getting more complex, we need to address larger patterns, such as attention cells, normalizations, feed-forward, mixed precision motifs, and higher level graphs that can be represented in linalg forms. However, there is no robust compiler framework to drive those graphs into efficient forms for the lower level passes to succeed, as suggested by the lower performance of the pure Lighthouse path versus Helion. Increasing the \textbf{coverage of the supported kernels} and the quality of the existing ones would drive changes to the entire stack, and improve all parts of the compiler and DSL frameworks alike.
 
Second, the upstream MLIR ecosystem is missing connections between its parts, and completeness of implementation. Cost modeling and target information are key for high-quality transformations, but MLIR does not yet have a general cost model and the target information is minimal. Moreover, there is no connection between the high-level changes (memory-focused) and the low-level ones (register-focused), for whole-system auto-tuning to make use of. Adding those missing parts would improve the \textbf{compilation process}, not only for a pure compiler like Lighthouse, but also DSL ones like Triton, cuTile and Helion.
 
Finally, improving \textbf{MLIR dialects and their transforms upstream}, making their semantics more robust, improving the ability to verify transformations, would lead to a robust infrastructure with which to make informed assumptions, cost modeling, and certified lowering from user program down to assembly code. This would also allow us to expand to new data types (e.g., FP8 on newer AMX generations and OCP MXFP~\cite{rouhani2023microscalingdataformatsdeep}) and new operations (e.g., asynchronous execution, distribution) with more confidence that the transforms are semantically correct.

\section{Conclusion}
\label{sec:con}
We have extended several GPU DSL pipelines to work on CPUs by plugging their lowering pipelines into the existing upstream MLIR x86 dialect nano-kernel transforms and operations, showing that lowering DSLs through upstream MLIR is feasible and, on our benchmarks, matches or beats PyTorch's CPU back-ends (Eager and Inductor).
 
This suggests a path to performance that bypasses the current limitations in high-level passes in the upstream MLIR framework (e.g., cache tiling, ingress forms, buffer control). Whether it enables efficient execution of generic dense linear algebra kernels on other CPU extensions from day zero remains to be tested.
 
By raising the abstraction from low-level intrinsics to tiled DSLs, we allow programmers and generative AI models to express the semantics of kernels on a hardware-friendly language, with efficient lowering to complex hardware, and reach competitive performance on new targets sooner.
 
 
 
\bibliographystyle{ACM-Reference-Format}
\bibliography{refs}
 
 
 
\noindent \textbf{Optimization Notice:} Software and workloads used in
performance tests may have been optimized for performance only on
Intel microprocessors.  Performance tests, such as SYSmark and
MobileMark, are measured using specific computer systems,
components, software, operations and functions.  Any change to any
of those factors may cause the results to vary.  You should
consult other information and performance tests to assist you in
fully evaluating your contemplated purchases, including the
performance of that product when combined with other products.
For more information go to \url{http://www.intel.com/performance}.
Intel, Xeon, and Intel Xeon Phi are trademarks of Intel Corporation in the U.S. and/or other countries.
 
 
\end{document}